\documentclass[12pt, a4paper]{article}

\usepackage[margin=28mm]{geometry}
\usepackage[T1]{fontenc}
\usepackage[utf8]{inputenc}
\usepackage{lmodern}
\usepackage{microtype}
\usepackage{authblk}
\usepackage{xcolor}
\usepackage{subcaption}
\definecolor{linkblue}{HTML}{174A73}

\usepackage{amsmath,amssymb,amsthm,mathtools}
\usepackage{bm}
\usepackage{graphicx}
\usepackage{booktabs}
\numberwithin{equation}{section}

\theoremstyle{definition}

\usepackage[numbers,sort&compress]{natbib}
\usepackage[colorlinks=true,linkcolor=linkblue,citecolor=linkblue,
  urlcolor=linkblue,bookmarksopen=true,pdfencoding=auto,psdextra]{hyperref}
\usepackage[nameinlink,noabbrev,capitalize]{cleveref}
\providecommand{\doi}[1]{\href{https://doi.org/#1}{doi:\nolinkurl{#1}}}
\hypersetup{
  pdftitle={Title of Your Theoretical Physics Paper},
  pdfauthor={First Author and Second Author},
  pdfsubject={Theoretical physics research}}

\newcommand{\Lag}{\mathcal{L}}

\newcommand{\ct}{c_\theta}
\newcommand{\st}{s_\theta}

\IfFileExists{scan_panels/01_yukawa.pdf}{}{}

\title{\textbf{\LARGE Exothermic inelastic scattering in two-fermion Higgs-portal dark matter}\\[0.4em]
}
\author{Parsa Ghorbani}
\affil{\it Department of Physics, Faculty of Science, Ferdowsi University of Mashhad, Mashhad, Iran}

\date{} 

\begin{document}
\maketitle
\begin{abstract}
We investigate exothermic inelastic scattering off xenon nuclei in
a model of two-component fermionic dark matter. The two nearly
degenerate Majorana fermions, $\chi_1$ and $\chi_2$, couple through
an off-diagonal Yukawa interaction to a real scalar singlet that
mixes with the Standard Model Higgs boson. We find that this
mechanism offers a viable interpretation of the excess associated
with the $248\,\mathrm{keV}$ recoil candidate reported by
LUX-ZEPLIN (LZ).
For the parameters in our scan that reproduce the observed relic
abundance, $\chi_2$ accounts for nearly half of the dark matter
today. Despite this sizable population, the predicted photon
flux from $\chi_2\to\chi_1\gamma\gamma$ remains below $5\%$ of
the INTEGRAL/SPI limit. We analyze the LZ search and high-energy
sideband data jointly using an approximate likelihood. The
solutions that pass our test at 90\% confidence span $\chi_1$
masses from $66$ to $926\,\mathrm{GeV}$. For these solutions,
$p$-wave suppression keeps the dark matter annihilation rate in
the Sun well below IceCube's limits for representative final
states.
The best fit in our scan, at $m_\text{DM}\simeq68\,\mathrm{GeV}$ and
$\delta\simeq780\,\mathrm{keV}$, has a higher likelihood than the
background-only hypothesis. \end{abstract}

\newpage
\tableofcontents
\section{Introduction}\label{sec:introduction}
The LUX-ZEPLIN (LZ) Collaboration recently reported the observation of a single high-energy nuclear recoil event, denoted LZ230616, in an extended recoil-energy analysis spanning approximately 5.4-270~$\mathrm{keV}$, with a total exposure of 2.84~$\mathrm{tonne~ yr}$ \cite{LZ:2026axp}. The event has a reconstructed recoil energy of $E_R=248\pm23_{\rm stat}\pm23_{\rm sys}~\mathrm{keV}$ and lies in a region with a very low expected background. The background-only hypothesis is disfavored with a maximum local significance of  3.4$\sigma$, which reduces to a global significance of 2.6$\sigma$ after accounting for the look-elsewhere effect. Although the statistical significance is insufficient to establish a dark matter (DM) discovery, the unusually high recoil energy and the absence of a corresponding low-energy excess motivate DM scenarios beyond conventional spin-independent elastic scattering. In particular, exothermic inelastic DM provides an attractive interpretation, since the mass difference between two nearly degenerate dark-sector states can be converted into nuclear recoil energy, enhancing the high-energy recoil spectrum while potentially suppressing the event rate at lower energies. 

Several DM interpretations of the $248\,\mathrm{keV}$ recoil candidate
reported by LZ~\cite{LZ:2026axp} have been proposed.
In \cite{DiMauro:2026ldr} endothermic scattering of pseudo-Dirac fermions
and of a thermal Higgsino is considered. Related studies examined Higgsinos at
the TeV scale~\cite{Fan:2026kxx,Freese:2026sga,Wu:2026nhi,Yin:2026jnn,Du:2026guj,Bisal:2026khf,Khan:2026pgu,Li:2026bkk} and beyond~\cite{Langhoff:2026ujr,Unwin:2026qep,Pallis:2026jdc,Hor:2026voa,Freese:2026mfi,Sheng:2026jek},
other electroweak multiplets~\cite{Visinelli:2026kgt,Smirnov:2026aqk,Nomura:2026qyq,Wang:2026ytg,Paul:2026okh,Murayama:2026apt,Ibe:2026hyg,Ahmed:2026qjg,Cerdeno:2026qio},
singlet--doublet DM~\cite{Borah:2026zwf,Bandyopadhyay:2026gjw,Lee:2026jxl,Nagata:2026pbj,Chakraborti:2026gmu} and sneutrinos~\cite{Lian:2026hpm,Langhoff:2026qgo}.
The rate can be sensitive to the fastest halo particles~\cite{McCabe:2026crm,OHare:2026nqi,Bozorgnia:2026emp,Das:2026jsq,Zhang:2026hmg,Shao:2026yio,Ghosh:2026txe}.
Neutrino searches targeting the Sun~\cite{Pospelov:2026ewn,DiMauro:2026dqp,Bose:2026ndd,Nguyen:2026lui,DiMauro:2026ymt,Luengas:2026tlf,Girmohanta:2026qzo,Qi:2026vyp},
collider searches~\cite{Kotlarski:2026pep,Cheung:2026byg,Maier:2026qpr,Wang:2026ssg} and experiments with other nuclear
targets~\cite{Su:2026rwz,Baer:2026yrt,Graham:2026huo,Kalhor:2026qll} offer complementary tests.

The composite DM with a leptophobic vector mediator is explored in \cite{Sannino:2026hkc}.
Related proposals include dark baryons~\cite{Asadi:2026iot,Jung:2026otm}, composite Higgs
models~\cite{Buttazzo:2026gxa} and hyperfine transitions in dark hadrons or atoms~\cite{Sheng:2026tqt,Chanda:2026wdl}.
Boosted DM~\cite{Liang:2026coz,Kannike:2026qyl,Alhazmi:2026efz,Mahapatra:2026glu,Rouzbehi:2026sah}, including DM accelerated by cosmic
rays~\cite{Heikinheimo:2026kwp,Chauhan:2026udz}, offers an alternative.
The scalar-mediated inelastic scattering with modified
Standard Model (SM) quark Yukawa studied couplings \cite{De:2026win}, while \citet{Leng:2026mwu} proposed
a radion portal for pseudo-Majorana DM. Other studies explored vector
mediators~\cite{Lee:2026wof,Du:2026lpa,Cabo-Almeida:2026uqw,He:2026idw,Okada:2026fef,DiMauro:2026syh,Zhu:2026dag,Ahmed:2026com,Tang:2026lgu}, pseudoscalar
mediators~\cite{Unwin:2026rdp,Yuan:2026djt,An:2026pkc,Arcadi:2026kev}, photon exchange~\cite{He:2026hqz,Wang:2026vpx,Yin:2026egz,Biondini:2026gbl}
and connections to neutrino masses~\cite{Das:2026uyy,Okada:2026upm,Borah:2026ris,Ahmed:2026jfv,McKeen:2026qdp}.

In Ref. \cite{Chattaraj:2026hui} elastic and inelastic scattering for several mediator
types is compared. Both elastic~\cite{Elahi:2026vlm,Khan:2026osp,CentellesChulia:2026ats,Anwar:2026ffj,Bera:2026ndp} and inelastic~\cite{Yuan:2026mum,Fan:2026hzw,Palmisano:2026kuj,Choudhury:2026qjz,Okada:2026eol,Kumar:2026lgi,Das:2026buc,Dai:2026mbu}
interpretations depend on the xenon response~\cite{Khan:2026nwp,Ge:2026xax,Ahmed:2026kan,Gu:2026vto}
and the LZ efficiency at high recoil energies~\cite{Newstead:2026znk}.
The empty high-energy sideband constrains endothermic models~\cite{Rodd:2026tyn,Delepine:2026ith}.
For exothermic DM~\cite{deLima:2026shq,Baer:2026fpy,Gemmell:2026yaw,Deka:2026zeu,Kim:2026euj}, \cite{Dent:2026bji} found that the same
sideband favors lighter particles with larger mass splittings.
Ref. \cite{Oliveira:2026jtn} showed how the surviving excited-state fraction affects the
recoil spectrum. Late decays~\cite{Jho:2026zzj} or DM self-scattering~\cite{Xing:2026civ} can
replenish this population. In a Higgs-portal model with two nearly
degenerate real scalars, \cite{Roy:2026bqn} linked exothermic scattering to the
gamma rays from the heavier scalar's decay.

Earlier studies of Higgs-portal DM examined the role of coannihilation
in models with two real scalars~\cite{Ghorbani:2016ScalarSplit} or two
singlet fermions~\cite{Ghorbani:2018SplitFermions}.
In a related model, two Dirac fermions and a real scalar can all be
stable and contribute to the DM density~\cite{Ghorbani:2026Multicomponent}.

Here we investigate two nearly degenerate Majorana fermions coupled
to the SM through a real singlet scalar. A $Z_2$ symmetry stabilizes
$\chi_1$, while $\chi_2$ can survive to the present day if decays and
conversions are sufficiently slow. The off-diagonal Yukawa coupling
and singlet-Higgs mixing induce exothermic scattering on a xenon
nucleus $X$, $\chi_2 X\to\chi_1 X$. The energy released can produce
a $248\,\mathrm{keV}$ recoil even for a slow $\chi_2$~\cite{Graham:2010ca}.
We set the diagonal Yukawa couplings to zero, eliminating tree-level
elastic scattering. The inelastic kinematics can also suppress
low-energy recoils. We test whether the predicted rate near
$248\,\mathrm{keV}$ can account for the event while remaining consistent
with the full LZ spectrum, the DM relic abundance and the INTEGRAL/SPI
bound on $\chi_2\to\chi_1\gamma\gamma$.

We introduce the model in Sec.~\ref{sec:framework} and discuss the
theoretical constraints on its parameters in Sec.~\ref{sec:theory}.
In Sec.~\ref{Sec:dmrelic}, we calculate the total relic abundance and
determine what fraction of the dark matter remains in the excited
state today. Section~\ref{sec:InvHiggs} presents the collider constraints
and the INTEGRAL/SPI bound on $\chi_2\to\chi_1\gamma\gamma$.
In Sec.~\ref{sec:lzrecoil}, we derive the xenon recoil spectrum and
describe our likelihood analysis of the LZ data. We present the
results of our parameter scan in Sec.~\ref{sec:results} and conclude
in Sec.~\ref{sec:conclusions}.
\section{Two-fermion dark matter}\label{sec:framework}
We introduce two gauge-singlet Majorana fermion mass eigenstates $\chi_1, \chi_2$
with the mass difference $m_{\chi_2}-m_{\chi_1}\equiv m_2-m_1=\delta$ for small $\delta>0$. Both fermions interact with the Standard Model (SM) particles through a real singlet scalar via Higgs portal,
\begin{equation}
\mathcal{L} \supset
-\frac{1}{2} \sum_{i=1,2}m_i \bar{\chi_i} \chi_i
-y_{12} S \bar{\chi_1} \chi_2
-\mu_{HS} S H^\dagger H.
\end{equation}
The Lagrangian enjoys a stabilizing $Z_2$ symmetry with 
\begin{equation}
\chi_1\rightarrow-\chi_1,\quad
\chi_2\rightarrow-\chi_2,\quad
S\rightarrow S
\label{eq:parity}
\end{equation}
and all SM fields are even. We restrict the dark Yukawa sector to real scalar couplings. The $Z_2$ symmetry stabilizes the lightest odd particle $\chi_1$,
but permits $\chi_2\to\chi_1+\text{even particles}$ when channels are available.
Retaining both $SH^\dagger H$ and $S\bar\chi_1\chi_2$ requires $S$ to be even
and the fermions to have the same parity. We choose both fermions to be odd.
Other parity assignments can also stabilize dark matter, but they may change the
interactions. For example, making $S$ and $\chi_1$ odd and $\chi_2$ even
allows $S\bar\chi_1\chi_2$ and stabilizes the lightest odd particle, while
forbidding $SH^\dagger H$ and the diagonal scalar Yukawas. The gauge and discrete symmetries also permit pseudoscalar interactions
$-i\,y^p_{ij} S\bar\chi_i\gamma_5\chi_j$, however we do not investigate this possibility here. \\
The complete scalar potential is
\begin{equation}
\begin{aligned}
V(H,S)={}&-\mu_H^2H^\dagger H
+\lambda_H(H^\dagger H)^2
+\mu_{HS}SH^\dagger H
+\frac{\lambda_{HS}}2S^2H^\dagger H\\
&+b_1S+\frac{b_2}{2}S^2
+\frac{\mu_S}{3}S^3+\frac{\lambda_S}{4}S^4 .
\end{aligned}
\label{eq:pot}
\end{equation}
The Higgs and the scalar vacuum expectation values (VEV) are chosen to be $\langle H\rangle=(0~v_{EW})^T/\sqrt2$, $ \langle S\rangle=0$
with $v_{EW}\simeq246\ {\rm GeV}$.
Tadpole equations fix two of the parameters in  Eq. \eqref{eq:pot}
\begin{equation}
\mu_H^2=\lambda_Hv_{EW}^2,\qquad
b_1=-\frac{\mu_{HS}v_{EW}^2}{2}.
\label{eq:tadpoles}
\end{equation}
We expand the potential in  Eq.  \eqref{eq:pot} around the vacuum with $H=(0~ h'+v_{EW})^T/\sqrt{2}$ and $S=s'$, and make a rotation in $(h',s')$ space by the angle $\theta$ to get the physical field states $(h,s)$ 
\begin{equation}
h'=c_\theta h-s_\theta s,\qquad
s'=s_\theta h+c_\theta s,
\end{equation}
which diagonalizes the Hessian matrix,
\begin{equation}
\mathcal H^2=
\begin{pmatrix}
2\lambda_Hv_{EW}^2 & \mu_{HS}v_{EW}\\[2mm]
\mu_{HS}v_{EW} & b_2+\lambda_{HS}v_{EW}^2/2
\end{pmatrix}.
\label{eq:hessian}
\end{equation}
Here \(h\) is the observed Higgs, \(c_\theta=\cos\theta\), and \(s_\theta=\sin\theta\). From fixed Higgs mass $m_h\simeq125$ GeV, and the  VEVs for the scalars in the model \( (v_{EW}, 0) \), three other parameters are fixed
\begin{equation}
\begin{aligned}
\lambda_{H}&=\frac{m_h^2c_\theta^2+m_s^2s_\theta^2}
{2v_{EW}^2},\\
\mu_{HS}&=\frac{(m_h^2-m_s^2)s_\theta c_\theta}{v_{EW}},\\
b_2&=m_h^2s_\theta^2+m_s^2c_\theta^2-\frac{1}{2}\lambda_{HS} v_{EW}^2.
\end{aligned}
\end{equation}
The scalar Yukawa interaction in the mass basis is
\begin{equation}
\Lag_{\chi,\rm int}=
-(\st h+\ct s)
\left(
y_{12}\bar\chi_1\chi_2\right).
\label{eq:fullinteraction}
\end{equation}
The SM interactions include
\begin{equation}
\begin{aligned}
\Lag_{{\rm SM},{\rm int}}\supset{}&
-\sum_f\frac{m_f}{v_{EW}}(\ct h-\st s)\bar f f\\
&+(\ct h-\st s)
\left(\frac{2m_W^2}{v_{EW}}W_\mu^+W^{-\mu}
+\frac{m_Z^2}{v_{EW}}Z_\mu Z^\mu\right).
\end{aligned}
\label{eq:SMinteraction}
\end{equation}
Scalar self-interactions follow from Eq.  \eqref{eq:pot}; they are needed for
scalar-pair annihilation, exotic Higgs decays, and finite-energy unitarity.
After fixing $m_h$  and $v_{EW}$, the free parameters of the two-Majorana Higgs portal dark matter model is 
\begin{equation}
{\cal P}=\{m_1,\delta,y_{12},m_s,\theta,
\lambda_{HS},\mu_S, \lambda_S\}.
\end{equation}

\section{Theoretical constraints}\label{sec:theory}
There are several theoretical constraints that restrict already the parameter space. These constraints consists of the bounded-from-below (BFB) condition, the vacuum stability, unitarity and perturbativity. 
With $x=H^\dagger H\ge0$ and $z=S^2\ge0$, the quartic potential can be written as
\begin{equation}
\begin{aligned}
V_4&=\lambda_Hx^2+\frac{\lambda_{HS}}2xz+\frac{\lambda_S}{4}z^2\\
&=\left(\sqrt{\lambda_H}\,x-\frac{\sqrt{\lambda_S}}2z\right)^2
+\left(\frac{\lambda_{HS}}2+\sqrt{\lambda_H\lambda_S}\right)xz.
\end{aligned}
\end{equation}
The necessary and sufficient conditions for strict quartic positivity
away from the origin are
\begin{equation}
\lambda_H>0,\qquad\lambda_S>0,\qquad
\lambda_{HS}>-2\sqrt{\lambda_H\lambda_S}.
\label{eq:bfb}
\end{equation}
The general copositivity method is discussed in \cite{Kannike:2012pe}. 
In addition to Eq.  \eqref{eq:tadpoles}, the eigenstates of the Hessian matrix Eq.  \eqref{eq:hessian} must be positive definite
\begin{equation}
2\lambda_Hv_{EW}^2>0,\qquad
2\lambda_Hv_{EW}^2\left(b_2+\frac12\lambda_{HS}v_{EW}^2\right)
-\mu_{HS}^2v_{EW}^2>0.
\label{eq:local}
\end{equation}
which is equivalent to $m_h^2,m_s^2>0$. This condition guarantees only the local vacuum stability. A complete vacuum stability for $(v_{EW}, 0)$, must include the global minimum condition of the scalar potential. In our numerical computations and scanning the space of parameters we check this this condition.
The perturbativity condition on the quartic coupling and the Yukawa coupling read
\begin{equation}
|\lambda_H|,\ |\lambda_{HS}|,\ |\lambda_S|<4\pi, ~~~~|y_{12}|<\sqrt{4\pi}.
\end{equation}
In the high-energy limit, we retain only the quartic scalar interactions
in the scattering amplitudes. Imposing the tree-level perturbative
unitarity condition $|\operatorname{Re}a_0|<1/2$ on each eigenvalue
of the $J=0$ partial-wave scattering matrix yields the following
bounds~\cite{Goodsell:2018tti}
\begin{equation}
|2\lambda_H|<8\pi,\qquad
|\lambda_{HS}|<8\pi,\qquad
|\alpha_+|<8\pi,\qquad
|\alpha_-|<8\pi,
\label{eq:unitarity}
\end{equation}
where
\begin{equation}
\alpha_\pm=\frac{1}{2}\left[
6\lambda_H+3\lambda_S
\pm\sqrt{(6\lambda_H-3\lambda_S)^2+4\lambda_{HS}^2}
\right].
\label{eq:eigenvalues}
\end{equation}

\section{DM relic abundance}\label{Sec:dmrelic}
\begin{figure}[t]
    \centering
    \includegraphics[width=0.65\linewidth]{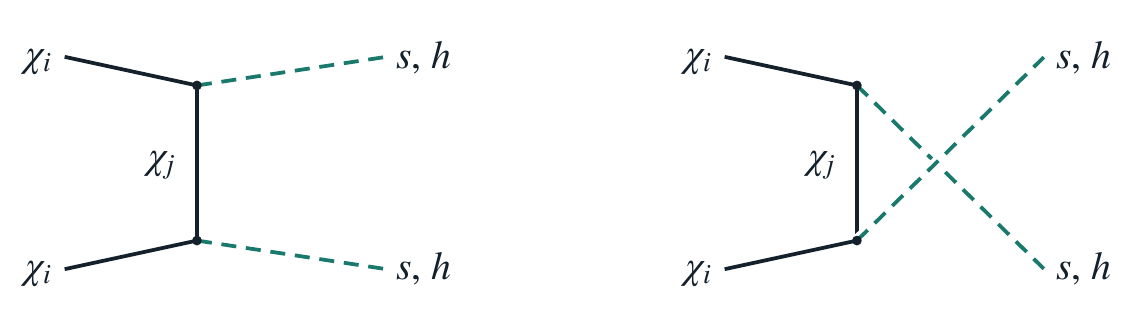}
    \par\smallskip
    {\small a) Annihilation}
    \medskip
   \includegraphics[width=\linewidth]{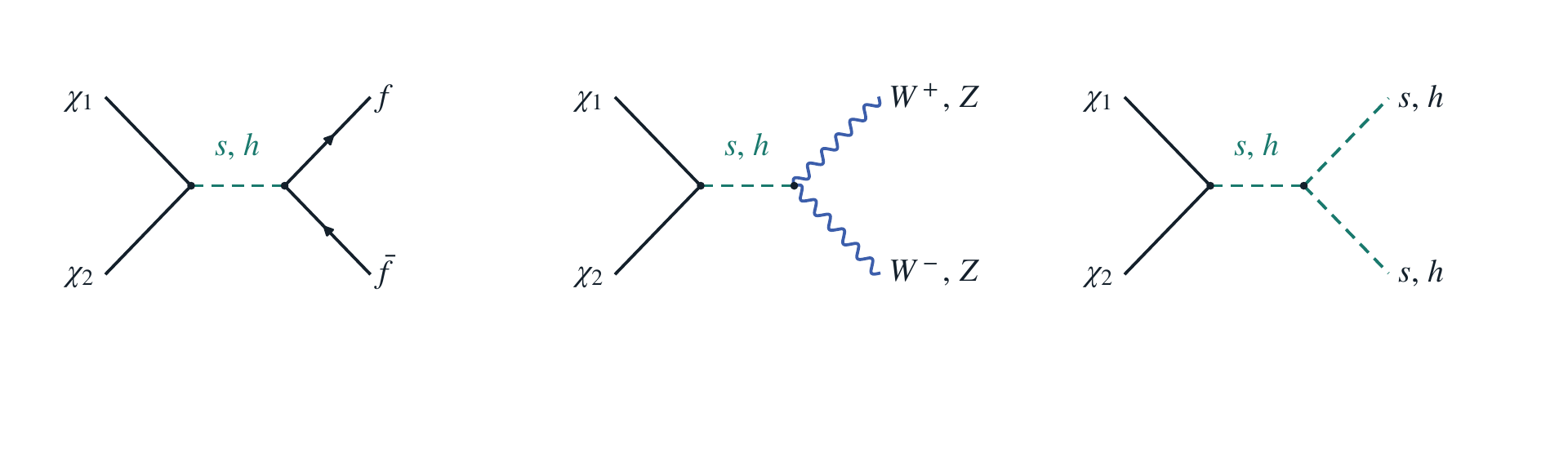}
\par\vspace{-1 cm}
{\small b) Coannihilation\par}
 \caption{Tree-level Feynman diagrams contributing to the dark
matter relic abundance. (a) Annihilation of identical Majorana
fermions into scalar pairs through $t$- and $u$-channel exchange
of $\chi_j$, with $i\neq j$. (b) Coannihilation of $\chi_1$
and $\chi_2$ into SM fermions, electroweak gauge bosons, or
scalar pairs through $s$-channel exchange of $h$ and $s$.}
   \label{fig:coann}
\end{figure}

The dark matter relic abundance should be calculated by the combined population of \(\chi_1\) and \(\chi_2\) through thermal freeze-out. 
Although \(\chi _1\) is the lightest \(Z_2\)-odd particle in the dark sector, the abundance of \(\chi _2\) cannot be neglected when the mass splitting is comparable to or smaller than the freeze-out temperature $T_f$. Therefore the total dark matter relic abundance is given by 
\begin{equation}
\Omega_{DM}h^2\equiv \Omega_{\chi_1}h^2+ \Omega_{\chi_2}h^2\simeq 0.120.
\end{equation}
Since the diagonal scalar-fermion interactions are absent, all tree-level dark fermion annihilation and coannihilation processes involve the off-diagonal Yukawa coupling \(y_{12}\). 
As seen in Figure \ref{fig:coann} at tree-level the annihilation of identical fermions \(\chi_i\chi_i\rightarrow hh,\;hs,\;ss\) is possible via an exchange of the other fermion in $u$- or $t$-channel. The coannihilation contributions come from \(\chi_1\chi_2\rightarrow f\bar f\), \(\chi_1\chi_2\rightarrow W^+W^-,\;ZZ\), and \(\chi_1\chi_2\rightarrow hh,\;hs,\;ss\), all through $s$-channel. Here \(f\) includes the accessible SM fermions with nonzero Higgs Yukawa couplings.
We must also consider $\chi_2 a\leftrightarrow\chi_1 a$, $
\chi_2\chi_2\leftrightarrow\chi_1\chi_1$, $
\chi_2\leftrightarrow\chi_1+\text{even particles}$ ,
where \(a\) is a bath particle. These processes preserve the total number of dark fermions, so they do not enter \(\sigma_{\rm eff}\) as annihilations. They establish or modify the relative populations and determine how much \(\chi_2\) survives today.
For \(\delta\ll T_f\), both fermions participate in thermal freeze-out.  Following \cite{Edsjo:1997bg}, in chemical equilibrium we have
\begin{equation}
\frac{n_2}{n_1}\simeq
\frac{n_2^{\rm eq}}{n_1^{\rm eq}}.
\end{equation}
For nonrelativistic Majoranas, each with two spin states we have 
\begin{equation}
\frac{n_2^{\rm eq}}{n_1^{\rm eq}}
\simeq
\left(\frac{m_2}{m_1}\right)^{3/2}
e^{-\delta/T}.
\end{equation}
As long as conversions between $\chi_1$ and $\chi_2$ maintain relative
chemical equilibrium, the evolution of their total number density,
$n=n_1+n_2$, is governed by a single Boltzmann equation,
\begin{equation}
\frac{dn}{dt}+3Hn
=-\langle\sigma_{\rm eff}v\rangle
\left(n^2-n_{\rm eq}^2\right),
\end{equation}
where $H$ is the Hubble expansion rate and
$n_{\rm eq}=n_1^{\rm eq}+n_2^{\rm eq}$. The thermally averaged
effective cross section receives contributions from both annihilation
and coannihilation processes and can be written as
\begin{equation}
\langle\sigma_{\rm eff}v\rangle
=r_1^2\langle\sigma_{11}v\rangle
+2r_1r_2\langle\sigma_{12}v\rangle
+r_2^2\langle\sigma_{22}v\rangle.
\end{equation}
Here, $\sigma_{11}$ and $\sigma_{22}$ denote the annihilation cross
sections of $\chi_1\chi_1$ and $\chi_2\chi_2$, respectively, while
$\sigma_{12}$ is the coannihilation cross section of $\chi_1\chi_2$,
each summed over all kinematically accessible annihilation channels.
The relative velocity of the incoming particles is denoted by $v$,
and $r_i=n_i^{\rm eq}/n_{\rm eq}$ is the equilibrium fraction of
each species. Since the two Majorana fermions have the same number
of internal degrees of freedom, their equilibrium abundances are
nearly equal at freeze-out for $\delta\ll T_f$, giving
$r_1\simeq r_2\simeq 1/2$.

To calculate the DM relic abundance, we employ the {\tt micrOMEGAs} package \cite{Alguero:2023zol} and require the combined abundance of the two Majorana states to lie within the $2\sigma$ range of the Planck measurement \cite{Planck:2018vyg},
\begin{equation}
0.118\leq\Omega_{\chi_1}h^2+\Omega_{\chi_2}h^2
\leq0.122.
\label{eq:relic_constraint}
\end{equation}
Although the two Majorana states have nearly equal abundances at freeze-out when chemical equilibrium is maintained and $\delta\ll T_f$, their relative populations may change considerably during the subsequent cosmological evolution. In particular, the conversion processes $\chi_2\chi_2\rightarrow\chi_1\chi_1$ and $\chi_2 a\rightarrow\chi_1 a$ can deplete the heavier state without changing the total DM number density. If these processes remain efficient at temperatures below the mass splitting, the abundance of $\chi_2$ becomes exponentially suppressed.
Since a sizable population of $\chi_2$ is needed to account for the LZ event through exothermic scattering, the calculation of the total relic abundance alone is not sufficient. To determine the individual abundances, the two Majorana fermions are treated as separate thermal sectors within {\tt micrOMEGAs}, and their evolution is described by coupled Boltzmann equations, including annihilation, coannihilation and conversions between the
two states. . The present-day fraction of the heavier state is then given by
\begin{equation}
f_2
=\frac{m_2Y_2(t_0)}
{m_1Y_1(t_0)+m_2Y_2(t_0)},
\label{eq:excited_fraction}
\end{equation}
where $Y_i=n_i/s_{\rm ent}$ is the comoving number density, $s_{\rm ent}$ is the entropy density, and $t_0$ denotes the present time. Assuming that the local DM fractions follow their cosmological values, the resulting $f_2$ enters directly into the calculation of the LZ recoil spectrum discussed in Sec. \ref{sec:lzrecoil}. Late-time decays and conversion processes must also be taken into account when determining this fraction. 

\section{Collider and galactic bounds}
\label{sec:InvHiggs}
For simplicity we assume that the scalar mass in limited to the range $65<m_s<120$. 
There is approximate one-sided 95\% confidence-level bounds of \(\sin\theta\lesssim0.31\) and \(0.27\) from the ATLAS and CMS inclusive Higgs signal strength measurements, respectively  \cite{ATLAS:2026pdi, CMS:2026zxu}.
LEP gives stronger, mass-dependent limit on the mixing angle \cite{ALEPH:2006tnd, LEPWorkingGroupforHiggsbosonsearches:2003ing}. For \(65<m_s\lesssim86\) GeV, LEP bound is \(\sin\theta \lesssim 0.154\).  Hence, for the mixing angle we take the conservative choice \(10^{-3}<\sin\theta\lesssim 0.15\) to be consistent with all existing collider bounds. 

\begin{figure}[t]
    \centering
    \captionsetup[subfigure]{labelformat=brace,skip=2pt}

    \begin{subfigure}[t]{0.48\linewidth}
        \centering
        \includegraphics[width=\linewidth,
            trim=0 0 420.28bp 0,clip]
            {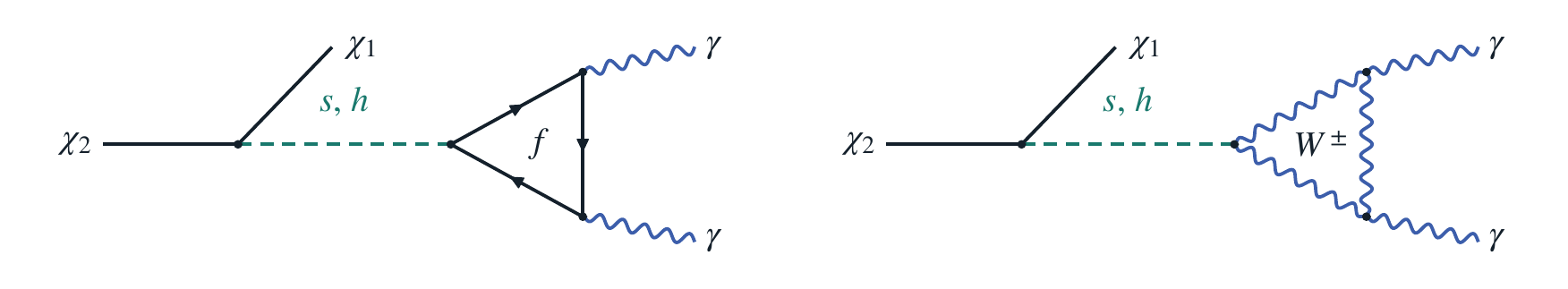}
        \caption{}
        \label{fig:chi2-f}
    \end{subfigure}
    \hfill
    \begin{subfigure}[t]{0.48\linewidth}
        \centering
        \includegraphics[width=\linewidth,
            trim=420.28bp 0 0 0,clip]
            {chi2_diphoton_triangles.pdf}
        \caption{}
        \label{fig:chi2-W}
    \end{subfigure}

 \caption{One-loop Feynman diagrams for the
diphoton decay $\chi_2\to\chi_1\gamma\gamma$ mediated by
the scalars $h$ and $s$, with a charged SM fermion (a)
or a $W^\pm$ boson (b) in the loop.}
    \label{fig:chi2-diphoton}
\end{figure}

If $\delta$ exceeds $2m_e$, the electron-pair channel opens and Galactic positron data become relevant \cite{Weiner:2012cb, Krnjaic:2025zjl, DelaTorreLuque:2023cef}. However, throughout our calculations we assume that $0<\delta < 2m_e$. With this assumption, the $\chi_1e^+e^-$, $\chi_1s$ and $\chi_1h$ final states are kinematically
closed. But the leading electromagnetic three-body decay 
$\chi_2\to\chi_1\gamma\gamma$, mediated by virtual $h$ and $s$ exchange is still allowed. The associated Feynman diagram for this decay channel is shown in Fig.~\ref{fig:chi2-diphoton} and is studied in \cite{JodlowskiLuRayleigh, Krnjaic:2025zjl}.

The photons emitted in the decay $\chi_2\to\chi_1\gamma\gamma$
can be probed by the SPI spectrometer aboard the INTEGRAL satellite.
Using 16 years of INTEGRAL/SPI observations, Krnjaic et al.~
\cite{Krnjaic:2025zjl} derived a 95\% credible lower bound on
the product of the DM mass and the excited-state lifetime,
$m_2\tau_{\gamma\gamma}$, as a function of the mass splitting
$\delta$, assuming that $\chi_2$ constitutes half of the present-day
DM density. The differential photon flux from the decay is given by
\begin{equation}
\frac{d\Phi_\gamma}{dE_\gamma}
=
D_\text{ROI}\frac{f_2\Gamma_{\gamma\gamma}}{4\pi m_2}
\frac{dN_\gamma}{dE_\gamma}
\end{equation}
where \(\Phi_\gamma\) is the photon flux arriving at Earth, $f_2=\rho_{\chi_2}/\rho_{\mathrm{DM}}$ is the present Galactic
excited-state fraction, and $D_\text{ROI}=0.9\times10^{23}$ GeV/cm$^{2}$ is the dark matter density integrated along the line of sight and over the observed solid angle assuming that both $\chi_1$ and $\chi_2$ have the Navarro–Frenk–White (NFW) profile at the Galactic region $|l|,|b|<47.5^\circ$. The photon distribution per decay is given by
\begin{equation}
\frac{dN_\gamma}{dE_\gamma}
=
\frac{280}{\delta}
\left(\frac{E_\gamma}{\delta}\right)^3
\left(1-\frac{E_\gamma}{\delta}\right)^3
\end{equation}
whose integration over $0<E_\gamma<\delta$ gives number of photons per decay which is $2$ here. 

Here, the diphoton decay $\chi_2\to\chi_1\gamma\gamma$
proceeds through both $h$ and $s$ exchange. Due to scalar mixing,
the products of couplings entering the two amplitudes have
opposite signs, resulting in destructive interference.
At diphoton invariant mass $t=(k_1+k_2)^2\leq\delta^2$, and by integrating out
both scalars, the effective interaction becomes
\begin{equation}
 \mathcal L_{\mathrm{eff}}\supset
 C_S\,\bar\chi_1\chi_2 F_{\mu\nu}F^{\mu\nu},\qquad
 C_S=\frac{\alpha A_\gamma(0)}{8\pi v}\,
 y_{12}s_\theta c_\theta
 \left(\frac{1}{m_s^2}-\frac{1}{m_h^2}\right).
 \label{eq:chi2-diphoton-coefficient}
\end{equation}
Here $\alpha=1/137.036$ is the electromagnetic fine-structure constant, and  $A_\gamma(0)=50/27$ in the leading
low-energy matching, which includes the charged-lepton, heavy-quark,
$W^\pm$ and hadronic contributions. For splitting $\delta$ approaching $2m_e$, the momentum dependence of the
electron loop can be retained by replacing $A_\gamma(0)$ by
$A_\gamma(t)$~\cite{Fradette:2018hhl,JodlowskiLuRayleigh}. In our scenario we are assuming always that $\delta$ is far from $2m_e$.


Averaging over the initial spin and including the $1/2!$ symmetry factor
for the two photons, to leading order in $\delta/m_1$ and in the
zero-momentum approximation for the photon form factor, the differential decay rate is given by~\cite{JodlowskiLuRayleigh,Krnjaic:2025zjl},
\begin{equation}
 \frac{d\Gamma_{\gamma\gamma}}{dt}
 \simeq\frac{|C_S|^2}{8\pi^3}\,t^2\sqrt{\delta^2-t},
 \label{eq:chi2-diphoton-differential}
\end{equation}
where $0< t<\delta^2$. Integrating over $t$ gives the total decay width, 
\begin{equation}
\displaystyle
 \Gamma_{\gamma\gamma}\simeq
 \frac{\alpha^2|A_\gamma(0)|^2}{3360\pi^5v^2}\,
 y_{12}^{\,2}s_\theta^2c_\theta^2
 \left(\frac{1}{m_s^2}-\frac{1}{m_h^2}\right)^2\delta^7.
 \label{eq:chi2-diphoton-width}
\end{equation}
The photons form a continuum. The predicted flux scales as
$f_2/(m_2\tau_{\gamma\gamma})$, where
$\tau_{\gamma\gamma}=\hbar/\Gamma_{\gamma\gamma}$ is the partial lifetime
in seconds when $\Gamma_{\gamma\gamma}$ is expressed in energy units.
The exclusion region in $\tau_{\gamma\gamma} m_{DM}$ vs. $\delta$ plot for our scenario is shown in the right panel of Fig.~5 of ~\cite{Krnjaic:2025zjl} which is a
95\% credible lower limit from 16 years of INTEGRAL/SPI data. For an exothermic interpretation
of the LZ candidate, the appropriate $\delta$ is the splitting inferred
from the xenon recoil kinematics~\cite{LZ:2026axp,Graham:2010ca}.

\section{LZ recoil spectrum}\label{sec:lzrecoil}

In our model, exothermic inelastic DM scattering proceeds through the process $\chi_2+X\rightarrow\chi_1+X$, where $X$ denotes the xenon nucleus and $\chi_2$ is the heavier Majorana fermion. Unlike elastic scattering, in which the recoil energy is entirely supplied by the kinetic energy of the incoming DM particle, exothermic scattering releases the mass difference between the two DM states. The minimum DM velocity required to produce a nuclear recoil of energy $E_R$ is given by \cite{Fan:2026hzw, Graham:2010ca, Dent:2026bji}
\begin{equation}
v_{\min}^{\rm exo}(E_R)=
\frac{1}{\sqrt{2m_X E_R}}
\left|
\frac{m_X E_R}{\mu_{2X}}-\delta
\right|,
\label{eq:vmin_exo}
\end{equation}
where $\mu_{2X}=m_2m_X/(m_2+m_X)$ is the reduced mass of the incoming DM particle and the target nucleus. An interesting feature of exothermic scattering is that $v_{\min}^{\rm exo}$ vanishes at a nonzero recoil energy
\begin{equation}
E_R^\ast=\frac{\mu_{2X}}{m_X}\delta.
\label{eq:recoil_characteristic}
\end{equation}
Thus, even slowly moving DM particles can produce sizable nuclear recoils without relying on the high-velocity tail of the Galactic DM distribution. With the  xenon nuclear mass $m_X\simeq122~\mathrm{GeV}$, the mass splitting corresponding to $E_R^\ast=248~\mathrm{keV}$ is
\begin{equation}
\delta\simeq248
\left(1+\frac{122~\mathrm{GeV}}{m_2}\right)
~\mathrm{keV}.
\label{eq:lz_splitting}
\end{equation}
Requiring the assumption $\delta<2m_e\simeq1.022~\mathrm{MeV}$ which  kinematically forbids the decay $\chi_2\rightarrow\chi_1e^+e^-$ leads to $m_2\gtrsim39~\mathrm{GeV}$, which is consistent with our choice of $m_2>65~\mathrm{GeV}$. We note, however, that Eq.  \eqref{eq:lz_splitting} only provides an estimate of the mass splitting relevant to the LZ event. The actual position and width of the recoil spectrum depend on the DM velocity distribution, the nuclear response and the detector efficiency.
Here, the inelastic scattering is mediated by the two physical scalars $h$ and $s$. Therefore, the effective DM-nucleon interaction can be written as
\begin{equation}
\mathcal{L}_{\rm eff}=C_N(q)\,
\bar{\chi}_1\chi_2\,\bar{N}N,
\end{equation}
where $N=p,n$ and the Wilson coefficient is given by
\begin{equation}
C_N(q)=
\frac{y_{12}m_Nf_N}{v}s_\theta c_\theta
\left(
\frac{1}{m_h^2+q^2}
-\frac{1}{m_s^2+q^2}
\right),
\label{eq:effective_nucleon}
\end{equation}
in which $m_N$ is the nucleon mass and $q=\sqrt{2m_X E_R}$ is the magnitude of the momentum transferred to the nucleus. We have neglected the small difference between the proton and neutron scalar couplings, hence we adopt $f_N\simeq0.308$ \cite{Roy:2026bqn}.

The corresponding zero-momentum spin-independent DM-nucleon reference cross section is given by
\begin{equation}
\sigma_{\rm SI}^{N}=\frac{\mu_{\chi N}^2}{\pi}|C_N(0)|^2=
\frac{\mu_{\chi N}^2m_N^2f_N^2}{4\pi v_{EW}^2}
y_{12}^2\sin^2(2\theta)
\left(
\frac{1}{m_h^2}-\frac{1}{m_s^2}
\right)^2,
\label{eq:inelastic_sigma_SI}
\end{equation}
where $\mu_{\chi N}=m_1m_N/(m_1+m_N)$ is the DM-nucleon reduced mass. Here we neglect corrections of order $\delta/m_1$. 

Since both Majorana states can be present in the Galactic halo, the recoil spectrum generally receives contributions from both exothermic and endothermic scattering. For the latter process, $\chi_1+X\rightarrow\chi_2+X$, the minimum DM velocity is
\begin{equation}
v_{\min}^{\rm endo}(E_R)=
\frac{1}{\sqrt{2m_X E_R}}
\left(
\frac{m_X E_R}{\mu_{1X}}+\delta
\right).
\label{eq:vmin_endo}
\end{equation}
Although the off-diagonal scalar interaction allows both exothermic and endothermic scattering, the latter is strongly restricted by kinematics. The endothermic process requires a minimum incident DM velocity of $v_{\rm thr}^{\rm endo}=\sqrt{2\delta/\mu_{1X}}$ and is therefore forbidden when $\delta>\mu_{1X}(v_{\rm esc}+v_E)^2/2$ \cite{Oliveira:2026jtn}. For DM masses around the electroweak scale and mass splittings of several hundred keV, as motivated by the LZ event, this condition is readily satisfied. A similar observation is made in the exothermic scalar Higgs-portal scenario of Ref. \cite{Roy:2026bqn}, where the endothermic contribution is found to be negligible in the parameter region yielding an order-one LZ event rate. Nevertheless, for completeness, we retain both scattering processes in the calculation of the nuclear recoil spectrum throughout our parameter scan.

We define the present-day fraction of the heavier DM state as $f_2=\rho_{\chi_2}/\rho_{\rm DM}$, with $\rho_{\rm DM}=\rho_{\chi_1}+\rho_{\chi_2}$. 
The differential recoil rate per unit detector mass receives
contributions from both exothermic and endothermic scattering
and is given by~\cite{Oliveira:2026jtn,Roy:2026bqn}
\begin{equation}
\begin{aligned}
\frac{dR}{dE_R}={}&
\frac{\rho_{\rm DM}\sigma_{\rm SI}^{N}}
{2\mu_{\chi N}^2}
\sum_X \xi_X A_X^2 F_X^2(q_X)
\mathcal{D}(q_X,m_s)
\\
&\times
\left[
\frac{f_2}{m_2}\eta(v_{\min,X}^{\rm exo})
+\frac{1-f_2}{m_1}\eta(v_{\min,X}^{\rm endo})
\right],
\end{aligned}
\label{eq:total_recoil_rate}
\end{equation}
where the sum runs over the xenon isotopes, $\xi_X$ and $A_X$
denote the mass fraction and mass number of isotope $X$,
respectively, and $F_X(q_X)$ is the corresponding spin-independent
nuclear form factor, normalized to $F_X(0)=1$. The momentum
transfer is given by $q_X=\sqrt{2m_X E_R}$, and the momentum dependence of the scalar propagators is encoded in
\begin{equation}
\mathcal{D}(q,m_s)=
\left[
\frac{m_h^2m_s^2}
{(m_h^2+q^2)(m_s^2+q^2)}
\right]^2,
\label{eq:propagator_factor}
\end{equation}
while the mean inverse velocity is defined as
\begin{equation}
\eta(v_{\min})=
\int_{|\mathbf{u}|>v_{\min}}
\frac{f_{\rm lab}(\mathbf{u})}{|\mathbf{u}|}
\,d^3\mathbf{u},
\end{equation}
with $f_{\rm lab}(\mathbf{u})$ being the normalized DM velocity distribution in the detector rest frame. Within the Standard Halo Model, we adopt a local DM density of $\rho_{\rm DM}=0.3~\mathrm{GeV/cm^3}$, a characteristic velocity of $v_0=238~\mathrm{km/s}$, a Galactic escape velocity of $v_{\rm esc}=544~\mathrm{km/s}$ and a laboratory velocity of $v_E=253.7~\mathrm{km/s}$.
For the spin-independent nuclear form factor, we adopt the Helm parametrization \cite{Helm:1956zz, Lewin:1995rx},
\begin{equation}
F_X^2(q_X)=
9\left[\frac{j_1(q_XR_X)}{q_XR_X}\right]^2
e^{-q_X^2s^2},
\label{eq:Helm}
\end{equation}
where $j_1(x)$ is the spherical Bessel function of the first kind, and the effective nuclear radius is given by
\begin{equation}
R_X=\sqrt{c_X^2+\frac{7}{3}\pi^2a^2-5s^2},
\end{equation}
with $c_X=(1.23A_X^{1/3}-0.60)~\mathrm{fm}$, $a=0.52~\mathrm{fm}$ and $s=0.9~\mathrm{fm}$. Although the Helm form factor provides a convenient description of the loss of nuclear coherence at finite momentum transfer, it may overestimate the recoil rate at energies relevant to the LZ event compared with more detailed nuclear shell-model calculations.
At the observed recoil energy of $248~\mathrm{keV}$, the
momentum transfer in xenon is approximately $246~\mathrm{MeV}$.
At such momentum transfers, the Helm form factor may
considerably overestimate the recoil rate. In the
nonrelativistic limit, the scalar-mediated interaction in
our model gives rise to the spin-independent operator
$\mathcal{O}_1=\mathbf{1}_{\chi}\mathbf{1}_N$, where
$\mathbf{1}_{\chi}$ and $\mathbf{1}_N$ denote the identity
operators in the spin spaces of the DM particle and the
nucleon, respectively. We therefore calculate the recoil
spectrum using the isotope-dependent xenon nuclear response
functions for this operator obtained from nuclear shell-model
calculations \cite{Oliveira:2026jtn, Roy:2026bqn}.

To estimate the number of nuclear recoil events expected at LZ, we follow the prescription of Ref. \cite{Roy:2026bqn} and fold the differential recoil rate with the nuclear recoil efficiency reported by the LZ Collaboration. The expected number of events is given by
\begin{equation}
N_\epsilon=
\mathcal{E}f_{\rm sci}
\int_{\mathcal{S}_\epsilon}dE_R\,
\epsilon(E_R)\frac{dR}{dE_R},
\label{eq:expected_LZ_events}
\end{equation}
where $\mathcal{E}=2.84~\mathrm{tonne~yr}$ is the LZ exposure, $\epsilon(E_R)$ is the nuclear recoil efficiency digitized from Supplemental Fig. S2 of Ref. \cite{LZ:2026axp}, and $\mathcal{S}_\epsilon=[5.4,299.9]~\mathrm{keV}$ denotes the recoil-energy interval covered by the digitized efficiency. The factor $f_{\rm sci}=0.9713$ accounts for the event losses associated with accidental prompt and delayed vetoes.  The range
$0.5\leq N_\epsilon\leq2$ is an illustrative benchmark for a single
event~\cite{Roy:2026bqn}, with no assigned confidence level. 
The LZ Collaboration performs a simultaneous fit to the
science, prompt veto, and delayed veto samples using an
extended unbinned likelihood in the $(S1_c,\log_{10}S2_c)$
plane~\cite{LZ:2026axp}. Oliveira~\cite{Oliveira:2026jtn}
approximates the science-sample likelihood using the projection in
Fig.~5 of Ref.~\cite{LZ:2026axp}. The three $S1_c$
intervals each contain 32 bins in the distance from the nuclear-recoil
median, measured in units of the band width in $\log_{10} S2_c$.
In this approximation, the two internal $S1_c$ boundaries at 250 and
500 detected photons correspond to $128.7$ and $232.3\,\mathrm{keV}$.
Within each interval the normalized nuclear-recoil template in Fig.~5
sets the fraction of the accepted signal in each bin.
With observed counts $n_i$ and fixed post-fit backgrounds $b_i$, the
likelihood for a signal strength $\lambda$ is
\begin{equation}
 \mathcal L_{\rm ROI}(\lambda)=
 \prod_{i=1}^{96}\mathrm{Pois}(n_i\mid b_i+\lambda s_i),
 \label{eq:lz_likelihood}
\end{equation}
where $\lambda=1$ gives the model prediction.

The high-energy sideband tests whether the spectrum extends too far
above the candidate. LZ observed no science events in this region
($800<S1_c<1700$ detected photons and $2.75<\log_{10} S2_c<4.3$)
in the $4.71$-tonne fiducial volume (Table~S6 of Ref.~\cite{LZ:2026axp}).
Its expected signal $N_{\rm SB}$ follows from
Eq.~\eqref{eq:expected_LZ_events} with the sideband response.
Ref.~\cite{Dent:2026bji} approximates this response by a
96\% efficiency over $350$--$680\,\mathrm{keV}$, an extrapolation
beyond the calibrated range. Neglecting the sideband background, the
count alone gives a one-sided 90\% Poisson upper limit of
$-\ln(0.10)\simeq2.30$ signal events. In a joint test this observation
enters once through
\begin{equation}
 \mathcal L_{\rm LZ}(\lambda)
 =\mathcal L_{\rm ROI}(\lambda)\,e^{-\lambda N_{\rm SB}} .
 \label{eq:combined_LZ_likelihood}
\end{equation}
For each parameter point, we perform a 90\% confidence-level
Feldman--Cousins test by keeping the shape of the recoil
spectrum fixed and allowing its overall normalization to
vary. The best-fit signal strength is defined as
\begin{equation}
\hat{\lambda}
=\underset{\lambda\geq 0}{\operatorname{arg\,max}}\,
\mathcal{L}_{\rm LZ}(\lambda),
\end{equation}
where $\lambda=1$ corresponds to the model prediction and
$\lambda=0$ to the background-only hypothesis. We then
construct the likelihood-ratio test statistic
\begin{equation}
t=-2\ln\frac{\mathcal{L}_{\rm LZ}(1)}
{\mathcal{L}_{\rm LZ}(\hat{\lambda})}.
\label{eq:lz_test_statistic}
\end{equation}
We denote by $t_{\rm obs}$ the value of the test statistic
evaluated using the observed LZ data. For each parameter
point, we generate simulated experiments by drawing Poisson
counts in the search bins and the high-energy sideband
under the model prediction ($\lambda=1$). The signal
strength is fitted independently in each simulated
experiment to obtain the corresponding value of $t$.
We estimate the Feldman--Cousins $p$-value, denoted by
$p_{\rm FC}$, as the fraction of simulated experiments for
which $t\geq t_{\rm obs}$. We accept a parameter point at
the 90\% confidence level if $p_{\rm FC}\geq0.10$.
In our scan, the observed recoil energy of $248\,\mathrm{keV}$
guides the choice of the mass splitting $\delta$ for each
DM mass through Eq.~\eqref{eq:recoil_characteristic}.
We then apply the joint likelihood test to all parameter
points that satisfy the relic density and INTEGRAL/SPI
constraints. The results are presented in
Sec.~\ref{subsec:lz-results}.

\section{Neutrino searches for dark matter in the Sun}
\label{sec:solar-neutrinos}

The same interaction that produces a recoil in xenon can also trap
dark matter in the Sun. A halo particle becomes gravitationally bound
if, after scattering on a solar nucleus, it moves more slowly than
the local escape speed. The annihilation products of captured
particles can decay into neutrinos that reach Earth.
IceCube~\cite{IceCube:Solar3yr,IceCube:Solar10yr} and
Super-Kamiokande~\cite{SuperK:Solar2015} search for an excess of
these neutrinos from the direction of the Sun.
To infer limits on elastic DM--nucleon scattering, both experiments
usually assume that capture and annihilation have reached equilibrium.
Since each annihilation removes two particles, the equilibrium
annihilation rate is half the capture rate,
$\Gamma_{\rm ann}=C_\odot/2$, provided other losses are negligible.

In our model, two effects can delay equilibration. After a
$\chi_2$ scatters into a $\chi_1$, the next collision must supply
the energy $\delta$ needed to reverse the transition. If this
threshold is out of reach, the captured $\chi_1$ can remain on an
extended orbit and spend little time in the solar
core~\cite{Blennow:Solar2018,Roy:2026bqn}. In addition, the leading
two-body annihilation channels are $p$-wave, so
$\sigma_{ij}v_{\rm rel}\propto v_{\rm rel}^2$ at low relative
speeds~\cite{Lopes:Solar2016}.
We therefore calculate the annihilation rate without assuming
equilibrium. Let $\mathcal{N}_i^\odot(\mathbf{x})$ denote the present
number density of captured $\chi_i$ particles at position $\mathbf{x}$
relative to the center of the Sun. Integrating over the solar volume
$V_\odot$ gives
\begin{equation}
  \Gamma_{\rm ann}
  = \frac{1}{2}\sum_{i,j=1}^{2}
    \int_{V_\odot} \mathrm{d}^3\mathbf{x}\,
    \mathcal{N}_i^\odot(\mathbf{x})\,\mathcal{N}_j^\odot(\mathbf{x})\,
    \langle\sigma_{ij}v_{\rm rel}\rangle_{\mathbf{x}} .
  \label{eq:solar-annihilation}
\end{equation}
The brackets denote an average over the velocity distributions of
the two particles at $\mathbf{x}$. The factor $1/2$ ensures that
each pair is counted once.
When $\chi_1\chi_1\to ss$ dominates, the neutrino spectrum depends
on how the two scalars decay. We therefore use the IceCube limits
for individual annihilation channels as reference values in
Sec.~\ref{subsec:solar-capture}.

\section{Results}\label{sec:results}
To explore the phenomenology of the model, we performed a numerical
scan over the parameter ranges listed in
Table~\ref{tab:conclusion-ranges}. We varied the DM mass $m_1$
between $65$ and $1000\,\mathrm{GeV}$ and the mass of the
singlet-like scalar $m_s$ between $65$ and $120\,\mathrm{GeV}$.
Our choice of the mass splitting was guided by the recoil energy
of the LZ event. As discussed in Sec.~\ref{sec:lzrecoil}, the energy
released in the transition $\chi_2\to\chi_1$ can produce a sizable
nuclear recoil even in the limit of vanishing incident velocity.
For each value of $m_1$, we therefore determined the range of
$\delta$ from Eq.~\eqref{eq:recoil_characteristic}, allowing the
characteristic recoil energy $E_R^\ast$ to vary within
$248\pm32.5\,\mathrm{keV}$. The width of this interval was obtained
by adding the statistical and systematic uncertainties of the
measured recoil energy in quadrature.

\subsection{Relic density, INTEGRAL/SPI and LZ constraints}
\label{subsec:excited-state-signals}
\begin{figure}[t]
  \centering
  \captionsetup{font=small,skip=6pt}
  \includegraphics[width=\linewidth]{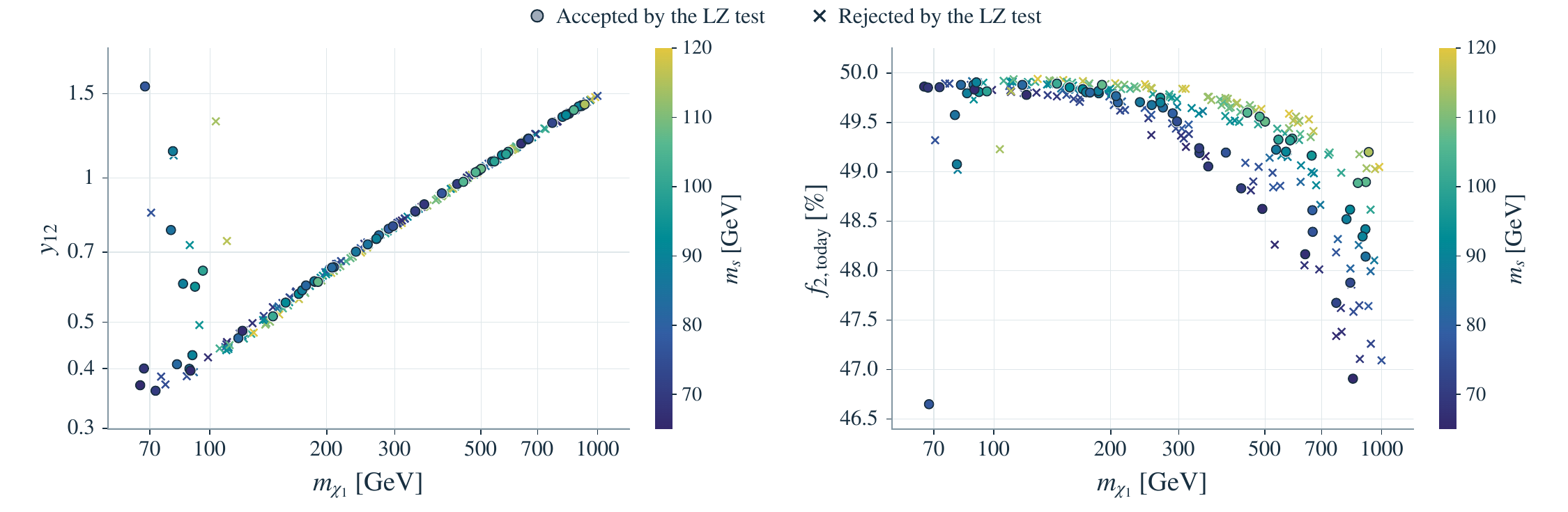}
  \caption{Yukawa coupling $y_{12}$ (left) and present-day $\chi_2$ mass
  fraction $f_2$ (right) versus $m_1\equiv m_{\chi_1}$. Filled circles
  mark the 61 points that pass our 90\% LZ likelihood test. Crosses
  mark the 184 that fail. Both $m_1$ axes and the $y_{12}$ axis are
  logarithmic. The $f_2$ axis and the color scale for $m_s$ are linear.}
  \label{fig:scan-relic}
\end{figure}
To explore the phenomenology of the model, we performed a numerical
scan over the parameter ranges listed in
Table~\ref{tab:conclusion-ranges}. We varied the DM mass $m_1$
between $65$ and $1000\,\mathrm{GeV}$ and the mass of the
singlet-like scalar $m_s$ between $65$ and $120\,\mathrm{GeV}$.
Our choice of the mass splitting was guided by the recoil energy
of the LZ event. As discussed in Sec.~\ref{sec:lzrecoil}, the energy
released in the transition $\chi_2\to\chi_1$ can produce a sizable
nuclear recoil even in the limit of vanishing incident velocity.
For each value of $m_1$, we therefore determined the range of
$\delta$ from Eq.~\eqref{eq:recoil_characteristic}, allowing the
characteristic recoil energy $E_R^\ast$ to vary within
$248\pm32.5\,\mathrm{keV}$. We obtained the uncertainty of
$32.5\,\mathrm{keV}$ by adding the statistical and systematic
uncertainties of the measured recoil energy in quadrature.

For each point in the scan, we calculated the total relic abundance
and the present-day fraction of $\chi_2$ using
\texttt{micrOMEGAs}. We retained the points satisfying
$0.118<\Omega_{\rm DM}h^2<0.122$ and evaluated the photon flux
from the diphoton decay of $\chi_2$. We found that all the points
with the correct relic abundance also satisfy the INTEGRAL/SPI
bound. The DM masses in this sample range from $66.1$ to
$999.4\,\mathrm{GeV}$, with mass splittings between $246$ and
$780\,\mathrm{keV}$. After applying the LZ likelihood test, the
upper end of the DM mass range decreases to $926.0\,\mathrm{GeV}$,
while the minimum and maximum values of $\delta$ remain unchanged.

An interesting feature of the scan is the correlation between
the Yukawa coupling $y_{12}$ and the DM mass. As shown in the
left panel of Fig.~\ref{fig:scan-relic}, most of the points with
$m_1>m_s$ lie along a narrow band, irrespective of whether they
pass the LZ likelihood test. This behavior can be understood from
the dominant annihilation channel at freeze-out. In the limit
$m_1\gg m_s$, the cross section for $\chi_i\chi_i\to ss$ scales
as $y_{12}^4/m_1^2$ at fixed relative velocity. Consequently,
a larger Yukawa coupling is required to maintain the observed
relic abundance as the DM mass increases, giving approximately
$y_{12}\propto\sqrt{m_1}$.

This expectation is borne out by our numerical results.
A least-squares fit in logarithmic coordinates to the points
with $m_1>m_s$ gives
\begin{equation}
  y_{12}\simeq 0.431
  \left(\frac{m_1}{100\,\mathrm{GeV}}\right)^{0.546}.
  \label{eq:yukawa-scaling}
\end{equation}
Restricting the fit to the points that pass the LZ likelihood
test changes the exponent only slightly, from $0.546$ to $0.536$.
The correlation between $y_{12}$ and $m_1$ is therefore largely
determined by the relic abundance requirement.
The low-mass solutions with $m_1<m_s$ lie above the main band in
Fig.~\ref{fig:scan-relic}. In this region, two $\chi_1$ particles
at rest cannot produce an $ss$ pair. At freeze-out, however, the
more energetic particles in the thermal distribution can still
annihilate through this channel. As $m_s-m_1$ increases, fewer pairs
reach the threshold, and a larger $y_{12}$ is needed to maintain
the same annihilation rate.
Seven of the thirteen solutions below threshold pass the LZ test.
Two of them illustrate how sensitive $y_{12}$ is to the mass gap
at nearly fixed $m_1$. At
$m_1\simeq67.6\,\mathrm{GeV}$, the scalar is only
$0.8\,\mathrm{GeV}$ heavier and $y_{12}\simeq0.40$. At BP2
(Table~\ref{tab:lz-survivors}), $m_1\simeq68.0\,\mathrm{GeV}$
and $m_s\simeq77.0\,\mathrm{GeV}$. The corresponding coupling,
$y_{12}\simeq1.55$, is nearly four times as large.

The right panel of Fig.~\ref{fig:scan-relic} shows that $\chi_2$
still accounts for nearly half of the DM today. Along the main
band, $f_2$ tends to decrease as $m_1$ increases, particularly for
lighter scalars. This trend develops during the thermal evolution.
Subsequent diphoton decays reduce $f_2$ by less than
$1.1\times10^{-6}$ in absolute terms. Applying the LZ test changes
the range of $f_2$ only slightly, from $46.65$--$49.94\%$ to
$46.65$--$49.91\%$.
We used the value of $f_2$ at each point to calculate the photon
flux from $\chi_2\to\chi_1\gamma\gamma$. The INTEGRAL/SPI curve
discussed in Sec.~\ref{sec:InvHiggs} assumes $f_2=1/2$. We digitized
this curve to obtain the 95\% credible lower bound $B_{95}(\delta)$
on $m_2\tau_{\gamma\gamma}$. Since the flux scales linearly with
$f_2$, its ratio to the observational upper limit is
\begin{equation}
  R_{\mathrm{SPI}}\equiv
  \frac{\Phi_\gamma}{\Phi_{\gamma,95}}
  =\frac{2f_2 B_{95}(\delta)}{m_2\tau_{\gamma\gamma}} .
  \label{eq:scan-spi-ratio}
\end{equation}
\begin{figure}[t]
  \centering
  \captionsetup{font=small,skip=6pt}
  \includegraphics[width=\linewidth]{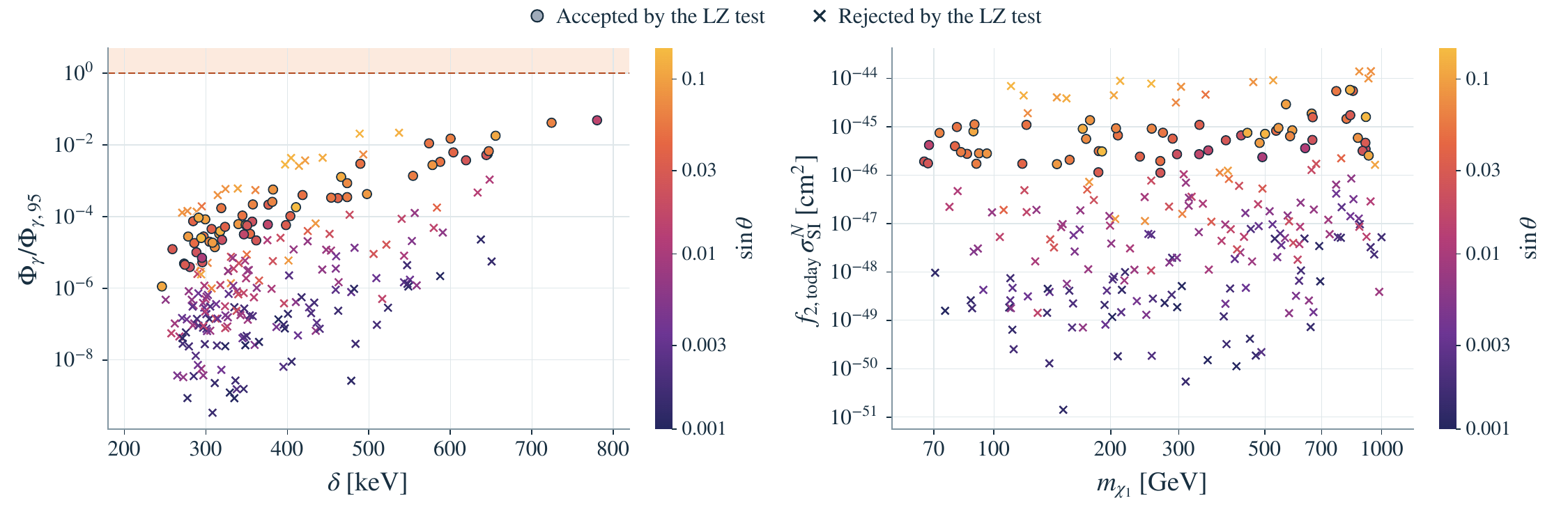}
  \caption{Diphoton flux relative to the 95\% INTEGRAL/SPI upper limit
  (left) and the weighted spin-independent cross section per nucleon
  $f_2\sigma_{\mathrm{SI}}^N$ (right). INTEGRAL/SPI excludes the shaded
  region above the dashed line at $R_{\mathrm{SPI}}=1$. Filled circles
  and crosses denote points accepted and rejected by the LZ test,
  respectively. The $\delta$ axis is linear. All other axes and both
  color scales for $\sin\theta$ are logarithmic.}
  \label{fig:scan-signals}
\end{figure}
Among the points that pass the LZ test, $R_{\mathrm{SPI}}$ ranges
from $1.13\times10^{-6}$ at BP9 to $4.87\times10^{-2}$ at BP2
(Fig.~\ref{fig:scan-signals}, left). BP2 comes closest to the
INTEGRAL/SPI limit despite having the smallest $f_2$. It has the
largest splitting, $\delta\simeq780\,\mathrm{keV}$, and the shortest
diphoton lifetime, $\tau_{\gamma\gamma}\simeq2.08\times10^{23}\,\mathrm{s}$.
Here the calculated fraction lowers the photon flux by $6.7\%$
relative to the assumption $f_2=1/2$, the largest correction in
the sample.
The LZ test has a much stronger effect on the weighted
spin-independent cross section per nucleon, $f_2\sigma_{\rm SI}^N$
(Fig.~\ref{fig:scan-signals}, right). Before the test, this quantity
spans seven orders of magnitude, from $1.41\times10^{-51}$ to
$1.41\times10^{-44}\,\mathrm{cm}^2$. The accepted points lie between
$1.12\times10^{-46}$ and $5.81\times10^{-45}\,\mathrm{cm}^2$.
BP7 lies at the upper end of this range. Its weighted cross section
is nearly 14 times that of BP2, yet its photon flux amounts to only
$9.37\times10^{-5}$ of the INTEGRAL/SPI limit. The scattering cross
section and the diphoton width share the same dependence on
$y_{12}$, $\theta$ and $m_s$
(Eqs.~\eqref{eq:inelastic_sigma_SI} and~\eqref{eq:chi2-diphoton-width}.
The additional factor of $\delta^7$ in the decay width strongly
suppresses the photon signal at the smaller splitting of BP7,
$\delta\simeq291\,\mathrm{keV}$.

The two-sided LZ test disfavors signals that are too weak as well
as those that are too strong. Many of the crosses near the bottom
of the right panel correspond to small mixing angles. The cross
section also falls as $m_s$ approaches $m_h$ because the $h$ and
$s$ exchange amplitudes partially cancel. In the accepted sample,
$\sin\theta$ ranges from $0.0107$ to $0.149$ and $m_s$ from
$65.5$ to $114.9\,\mathrm{GeV}$.

The range of $f_2\sigma_{\rm SI}^N$ spanned by the accepted points
cannot be interpreted as a mass-independent LZ bound. Consider,
for example, two solutions with $m_1\simeq118$ and
$678\,\mathrm{GeV}$. Their weighted cross sections differ by less
than $1\%$ and are both close to $1.72\times10^{-46}\,\mathrm{cm}^2$.
The lighter solution predicts $0.448$ events in the search region
and passes the test ($p_{\rm FC}=0.891$). The heavier one predicts
only $0.086$ events and fails ($p_{\rm FC}=0.062$).
Part of this difference follows from the lower number density
of heavier DM particles at fixed halo mass density. The mass
splittings also differ, $462\,\mathrm{keV}$ for the lighter
solution and $331\,\mathrm{keV}$ for the heavier one, changing
the range of incident velocities that contribute at each recoil
energy (Eq.~\eqref{eq:total_recoil_rate}). We examine how the
resulting spectra affect the LZ fit in Sec.~\ref{subsec:lz-results}.

\subsection{Xenon recoil spectra and the LZ event}
\label{subsec:lz-results}

The two examples at the end of Sec.~\ref{subsec:excited-state-signals}
have characteristic recoil energies of $227.5$ and
$280.3\,\mathrm{keV}$, yet their spectra peak only a few keV apart,
at $164$ and $161\,\mathrm{keV}$, respectively. Although the minimum
speed for down-scattering vanishes at $E_R^\ast$, the xenon response
and the detector efficiency also shape the spectrum. At
$248\,\mathrm{keV}$, the shell-model response for $\mathcal{O}_1$ is
already falling toward a diffraction minimum~\cite{Hoferichter:2016xenon}.

\begin{figure}[t]
  \centering
  \includegraphics[width=\linewidth]{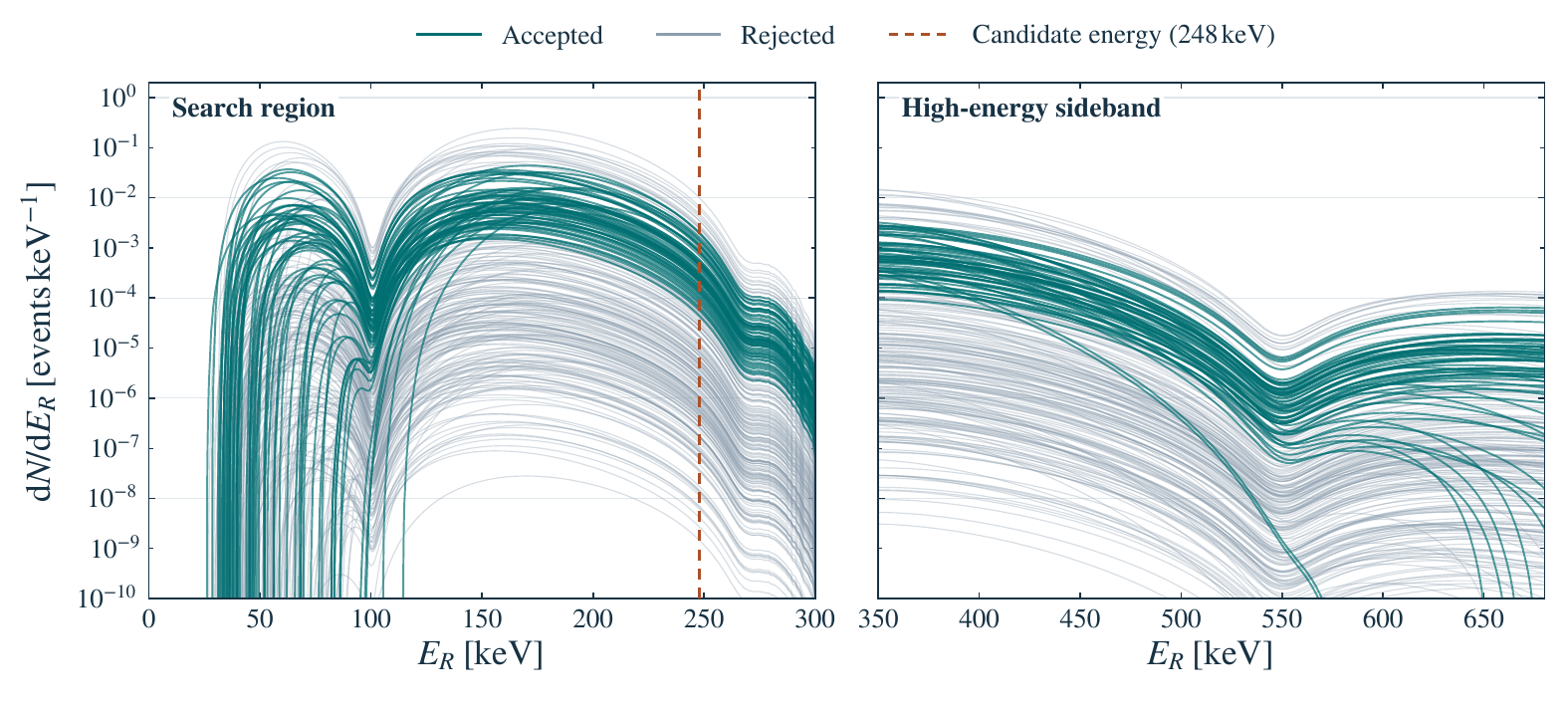}
  \caption{Expected xenon recoil spectra for an LZ exposure of
  $2.84\,\mathrm{tonne\,yr}$. The left panel includes the search
  efficiency and the right panel assumes a 96\% efficiency in the
  high-energy sideband. Teal and gray curves show the spectra
  accepted and rejected, respectively, by the joint test. The dashed
  line marks the reconstructed energy of LZ230616 ($248\,\mathrm{keV}$).
  Both panels show
  true recoil energy on a linear scale and the expected number of
  events per keV on a logarithmic scale.}
  \label{fig:lz-recoil-spectra}
\end{figure}
All 245 spectra in the left panel of Fig.~\ref{fig:lz-recoil-spectra}
peak below $195\,\mathrm{keV}$, placing LZ230616 on the high-energy
tail of each spectrum. Of the 61 spectra that pass the LZ test,
51 peak between $157$ and $194\,\mathrm{keV}$ and the other ten
between $56$ and $64\,\mathrm{keV}$, to the nearest keV.
Integrating the spectra in the right panel over the high-energy
sideband gives at most $0.97$ events, well below the one-sided
90\% upper limit of $2.30$ events. The sideband alone thus excludes
none of the points. Since LZ observed no events there, a larger
sideband yield still reduces the joint likelihood through the
factor $e^{-\lambda N_{\rm SB}}$ in
Eq.~\eqref{eq:combined_LZ_likelihood}.
Of the 184 points that fail the joint test, 168 give a better
fit when we increase the signal ($\hat\lambda>1$) and 16 when
we decrease it ($\hat\lambda<1$).%
\footnote{We calibrated the Feldman--Cousins test with $10^6$
simulated experiments per point. For one point, the 95\% Monte
Carlo interval for $p_{\rm FC}$ straddled the acceptance threshold
of $0.10$. Increasing the total to $1.8\times10^8$ simulations
for this point gave $p_{\rm FC}=0.10008$.}
The accepted points predict $0.145$ to $3.59$ events in the search
region. Down-scattering accounts for more than $99.5\%$ of the signal
in each case. We imposed no separate cut on the total yield.
Only 26 of the 61 accepted points fall in the illustrative range
$0.5\leq N_\epsilon\leq2$ introduced in Sec.~\ref{sec:lzrecoil}.

\begin{table}[t]
  \centering
  \caption{Nine representative benchmarks from the accepted sample,
  ordered by $m_1$. We give $E_R^\ast$ for $m_X=122\,\mathrm{GeV}$
  and quote $\sigma_{\rm SI}^N$ before weighting by $f_2$.
  The expected counts $N_1$, $N_2$ and $N_3$ in successive intervals
  of increasing $S1_c$ sum to $N_\epsilon$ up to rounding. The
  candidate lies in the third interval. $N_{\rm SB}$ is the expected
  sideband count and $p_{\rm FC}$ is the fraction of simulated
  experiments with $t\geq t_{\rm obs}$.}
  \label{tab:lz-survivors}
  \smallskip
  \footnotesize
  \setlength{\tabcolsep}{1.5pt}
  \renewcommand{\arraystretch}{1.23}
  \begin{tabular*}{\linewidth}{@{\extracolsep{\fill}}l*{9}{r}@{}}
    \toprule
    \textbf{Quantity} & \textbf{BP1} & \textbf{BP2} & \textbf{BP3} & \textbf{BP4} & \textbf{BP5} & \textbf{BP6} & \textbf{BP7} & \textbf{BP8} & \textbf{BP9} \\
    \midrule
    $m_1$ [GeV] & $66.12$ & $68.04$ & $89.12$ & $169.49$ & $268.81$ & $500.43$ & $828.98$ & $843.28$ & $925.96$ \\
    $\delta$ [keV] & $644.19$ & $780.12$ & $600.31$ & $465.96$ & $361.72$ & $348.73$ & $290.98$ & $284.31$ & $245.97$ \\
    $y_{12}$ & $0.3692$ & $1.5533$ & $0.3960$ & $0.5728$ & $0.7470$ & $1.0453$ & $1.3536$ & $1.3618$ & $1.4249$ \\
    $m_s$ [GeV] & $66.10$ & $76.98$ & $66.07$ & $92.28$ & $89.28$ & $107.84$ & $91.35$ & $65.51$ & $114.90$ \\
    $\theta$ [rad] & $0.0266$ & $0.0152$ & $0.0599$ & $0.1152$ & $0.0267$ & $0.1359$ & $0.1188$ & $0.0385$ & $0.1107$ \\
    $\lambda_{HS}$ & $-0.036$ & $0.105$ & $0.078$ & $0.143$ & $0.106$ & $-0.129$ & $-0.043$ & $0.013$ & $-0.135$ \\
    $\mu_S$ [GeV] & $0.70$ & $16.74$ & $-10.69$ & $-11.75$ & $-19.52$ & $7.74$ & $12.08$ & $8.42$ & $-7.99$ \\
    $\lambda_S$ & $0.1207$ & $0.3451$ & $0.2835$ & $0.5641$ & $0.5619$ & $0.3532$ & $0.3068$ & $0.1398$ & $0.2451$ \\
    \midrule
    $f_2$ & $0.4986$ & $0.4665$ & $0.4983$ & $0.4984$ & $0.4970$ & $0.4951$ & $0.4862$ & $0.4691$ & $0.4920$ \\
    $E_R^\ast$ [keV] & $226.4$ & $279.3$ & $253.4$ & $270.9$ & $248.8$ & $280.4$ & $253.6$ & $248.4$ & $217.3$ \\
    $\sigma_{\rm SI}^{N}$ [$10^{-46}\,\mathrm{cm}^2$] & $3.85$ & $9.00$ & $22.55$ & $18.27$ & $2.26$ & $14.45$ & $119.47$ & $117.92$ & $5.17$ \\
    \midrule
    $N_1$ & $0.0111$ & $0.0002$ & $0.0347$ & $0.0473$ & $0.0201$ & $0.0617$ & $1.2484$ & $1.4078$ & $0.1698$ \\
    $N_2$ & $0.6332$ & $0.4182$ & $2.1665$ & $1.1048$ & $0.1219$ & $0.3737$ & $2.2365$ & $2.1449$ & $0.1005$ \\
    $N_3$ & $0.0185$ & $0.0350$ & $0.0811$ & $0.0336$ & $0.0027$ & $0.0089$ & $0.0449$ & $0.0421$ & $0.0018$ \\
    $N_\epsilon$ & $0.6629$ & $0.4533$ & $2.2822$ & $1.1857$ & $0.1447$ & $0.4443$ & $3.5297$ & $3.5949$ & $0.2721$ \\
    $N_{\rm SB}$ & $0.0131$ & $0.0874$ & $0.1646$ & $0.1254$ & $0.0099$ & $0.0418$ & $0.1962$ & $0.1810$ & $0.0069$ \\
    $p_{\rm FC}$ & $0.862$ & $0.820$ & $0.261$ & $0.743$ & $0.102$ & $0.901$ & $0.185$ & $0.197$ & $0.104$ \\
    \bottomrule
  \end{tabular*}
\end{table}

Table~\ref{tab:lz-survivors} shows how the signal is distributed
among the three $S1_c$ intervals for nine representative benchmarks.
For 59 of the 61 accepted points, more than half of the signal
falls in the middle interval. The highest interval, which contains
LZ230616, accounts for just $0.65\%$ to $7.7\%$ of the signal.
BP8 predicts the most events overall ($3.59$), but BP3 gives
the largest yield in the highest interval ($N_3=0.081$).
To see how the DM mass affects the spectrum, consider BP3 and BP7.
Their characteristic recoil energies are nearly identical
($253.4$ and $253.6\,\mathrm{keV}$). As $E_R$ decreases below
$E_R^\ast$, the minimum incident speed rises more rapidly for
the lighter fermion at BP3 (Eq.~\eqref{eq:vmin_exo}). This
suppresses low-energy recoils at BP3, leaving $3.6\%$ of the
signal in the highest interval compared with $1.3\%$ at BP7.
BP3 also allows a direct comparison with the scalar benchmark in Table~I of \cite{Roy:2026bqn}. Both have a splitting
close to $600\,\mathrm{keV}$, with DM masses of $89.1$ and
$100\,\mathrm{GeV}$, respectively. For an LZ exposure of
$2.84\,\mathrm{tonne\,yr}$, \cite{Roy:2026bqn} predicts $0.216$ events
in the true recoil-energy interval $215$--$269.9\,\mathrm{keV}$.
Integrating the efficiency-weighted rate in
Eq.~\eqref{eq:expected_LZ_events} over the same interval gives
$0.267$ events for BP3. Among the accepted points, the largest
yield in this interval is $0.276$ events at
$m_1\simeq80.3\,\mathrm{GeV}$.
For BP3, the difference between $0.267$ events and $N_3=0.081$
comes almost entirely from the lower edge of the interval. In
our reconstruction, the highest $S1_c$ interval covers
$232.3$--$300\,\mathrm{keV}$. Extending it down to
$215\,\mathrm{keV}$ adds $0.188$ events, while lowering its
upper edge to $269.9\,\mathrm{keV}$ removes only $0.002$.

\begin{figure}[t]
  \centering
  \includegraphics[width=\linewidth]{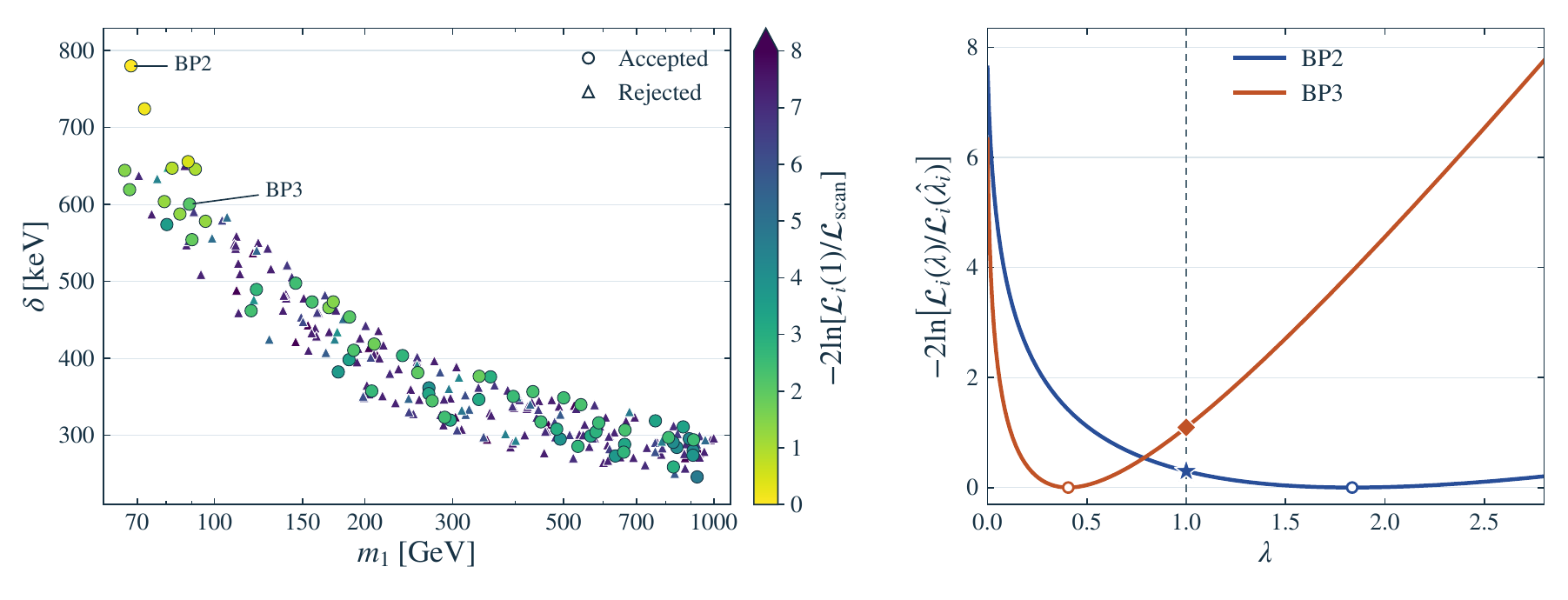}
  \caption{LZ likelihood ratios including the high-energy sideband.
  The left panel shows $D_i$ in the $(m_1,\delta)$ plane, with
  $m_1$ on a logarithmic scale. Yellow marks the highest likelihoods.
  The color scale saturates at $D_i=8$. Circles and triangles
  denote points that pass and fail the pointwise test, respectively.
  The right panel shows how $-2\ln[\mathcal L_i(\lambda)/
  \mathcal L_i(\hat\lambda_i)]$ varies with signal strength for BP2
  and BP3. Open circles mark the best fits. The star and diamond
  mark the model predictions at $\lambda=1$ (dashed line).}
  \label{fig:lz-likelihood}
\end{figure}

We use the interval of \cite{Roy:2026bqn} only for this comparison.
To rank the points in the scan, we evaluate the joint likelihood
of all 96 search bins and the sideband at the predicted signal
strength, $\lambda=1$. For each point $i$, we define
\begin{equation}
 D_i=-2\ln\frac{\mathcal L_i(1)}{\mathcal L_{\rm scan}},
 \qquad
 \mathcal L_{\rm scan}=\max_{j=1,\ldots,245}\mathcal L_j(1).
 \label{eq:lz-scan-comparison}
\end{equation}
The four highest likelihoods in the left panel of
Fig.~\ref{fig:lz-likelihood} occur at masses between $68$ and
$89\,\mathrm{GeV}$. BP2 gives the best fit at
$m_1=68.04\,\mathrm{GeV}$ and $\delta=780.12\,\mathrm{keV}$.
The next best fit, at $m_1=72.42\,\mathrm{GeV}$ and
$\delta=724.29\,\mathrm{keV}$, has $D_i=0.16$. The slope of the
band reflects the recoil-energy requirement in
Sec.~\ref{subsec:excited-state-signals}. Each point represents a
single choice of the remaining model parameters, so the band
cannot be interpreted as a confidence region in $(m_1,\delta)$.

The contributions to $D_{\rm BP3}$ show why BP2 gives a better
overall fit. In the interval containing LZ230616, BP3 predicts
more than twice as many events as BP2 ($0.081$ versus $0.035$).
This interval favors BP3 and contributes $-1.57$ to
$D_{\rm BP3}$. In the middle interval,
however, BP3 predicts $2.17$ events compared with $0.42$ for BP2.
The contribution of $+3.50$ from this interval more than offsets
the gain near the candidate. The lowest interval and the sideband
together add $0.17$, bringing $D_{\rm BP3}$ to $2.10$.

The right panel shows how well the predicted rate agrees with the
data for each spectral shape. Here we vary the normalization of
each spectrum and compare its likelihood with its own maximum.
The best fit lies above the predicted rate for BP2
($\hat\lambda=1.835$) and below it for BP3
($\hat\lambda=0.406$). At $\lambda=1$, the curves give
$t_{\rm obs}=0.298$ and $1.094$, respectively
(Eq.~\eqref{eq:lz_test_statistic}). Both predictions pass the
pointwise 90\% Feldman--Cousins test, with $p_{\rm FC}=0.820$
for BP2 and $0.261$ for BP3.

\subsection{Solar capture and neutrino constraints}
\label{subsec:solar-capture}

For the 61 points that pass the LZ likelihood test, the solar capture
rate $C_\odot$ ranges from $8.3\times10^{17}\,\mathrm{s}^{-1}$ at BP9
to $1.04\times10^{20}\,\mathrm{s}^{-1}$ at BP3. We obtained these rates
using the BS05(OP) solar model~\cite{Bahcall:2005BS05} and the local
halo mass fractions $1-f_2$ and $f_2$ for $\chi_1$ and $\chi_2$,
respectively. Although $\chi_2$ makes up slightly less than half of
the local dark matter, its down-scattering on solar nuclei,
$\chi_2 A\to\chi_1 A$, accounts for at least $85.7\%$ of all captures
at every point.

We followed the orbits of captured particles over the age of the Sun,
allowing for further inelastic scattering. Inserting the resulting density
profiles $\mathcal{N}_i^\odot(\mathbf{x})$ and local velocity
distributions into Eq.~\eqref{eq:solar-annihilation} gives a
present-day annihilation rate of
\[
  4.6\times10^{3}\,\mathrm{s}^{-1}
  \lesssim \Gamma_{\rm ann}
  \lesssim 9.8\times10^{11}\,\mathrm{s}^{-1}.
\]
For 54 of the 61 points, $\chi_1\chi_1\to ss$ contributes more than
$95\%$ of this rate.

To assess the effect of rapid thermalization, we kept $C_\odot$ fixed
at each point and assumed that all captured particles promptly settle
into a thermal distribution of $\chi_1$ in the solar core. The largest
annihilation rate in this case occurs at BP3, where it rises from
$2.2\times10^{11}$ to $4.8\times10^{14}\,\mathrm{s}^{-1}$. Even then,
it reaches only $9.2\times10^{-6}$ of the equilibrium value
$C_\odot/2$. BP3 also has the shortest capture--annihilation
equilibration time, $1.5\times10^{12}$ years, far longer than the
age of the Sun.

We compared the rates for rapid thermalization with the 90\% C.L.\
upper limits for pure $b\bar b$ and $\tau^+\tau^-$ final states
from the three-year IceCube search~\cite{IceCube:Solar3yr}. We
interpolated the limits logarithmically in both mass and rate.
BP7 comes closest in both channels. Its predicted rate is
$1.4\times10^{-8}$ of the $b\bar b$ limit and $2.0\times10^{-6}$ of
the $\tau^+\tau^-$ limit. As a separate reference, Eq.~(78) in \cite{Roy:2026bqn} infer a $W^+W^-$ limit of
$5.4\times10^{21}\,\mathrm{s}^{-1}$ at $m_1=100\,\mathrm{GeV}$
from the ten-year IceCube
search~\cite{IceCube:Solar10yr}. These comparisons suggest that
current solar neutrino searches are unlikely to exclude any of the
61 points.

\section{Conclusions}\label{sec:conclusions}
We investigated whether exothermic dark matter scattering on xenon
could account for the $248\,\mathrm{keV}$ recoil candidate LZ230616.
In our model, two nearly degenerate Majorana fermions, $\chi_1$ and
$\chi_2$, couple off-diagonally to a real singlet scalar that mixes
with the Higgs boson. When $\chi_2$ scatters off a xenon nucleus
and converts into $\chi_1$, the energy released can produce such a
recoil even at low incident speeds.

In the solutions that reproduce the observed relic abundance,
$\chi_2$ still accounts for nearly half of the dark matter today.
The same interaction that allows down-scattering also induces the
decay $\chi_2\to\chi_1\gamma\gamma$. Despite the sizable surviving population of $\chi_2$, the
diphoton decay width is strongly suppressed by its $\delta^7$
dependence. The predicted photon flux remains below $5\%$
of the 95\% INTEGRAL/SPI upper limit throughout the sample.

Our approximate pointwise test of the LZ search and sideband data
accepts 61 points at 90\% confidence, with dark matter masses
ranging from about $66$ to $926\,\mathrm{GeV}$
(Table~\ref{tab:conclusion-ranges}). For $m_1>m_s$, the relic
abundance ties the Yukawa coupling $y_{12}$ closely to $m_1$.
The LZ test leaves this relation nearly unchanged while narrowing
the range of the weighted scattering cross section
$f_2\sigma_{\rm SI}^N$ from seven orders of magnitude to less
than two.

\begin{table}[t]
  \centering
  \caption{Scan ranges and the smallest and largest values found
  after each selection. We varied $\delta$ with $m_1$ to keep
  $E_R^\ast$ within about $32.5\,\mathrm{keV}$ of the candidate
  energy. The ranges in the last two columns can contain gaps.}
  \label{tab:conclusion-ranges}
  \small
  \setlength{\tabcolsep}{4pt}
  \renewcommand{\arraystretch}{1.10}
  \begin{tabular*}{\linewidth}{@{\extracolsep{\fill}}lccc@{}}
    \toprule
    Parameter & Input range & Relic density and SPI & After LZ \\
    \midrule
    $m_1$ [GeV] & $[65,\,1000]$ & $[66.12,\,999.38]$ & $[66.12,\,925.96]$ \\
    $\delta$ [keV] & $[241.76,\,807.05]$ & $[245.97,\,780.12]$ & $[245.97,\,780.12]$ \\
    $y_{12}$ & $[0.1,\,2]$ & $[0.360,\,1.553]$ & $[0.360,\,1.553]$ \\
    $m_s$ [GeV] & $[65,\,120]$ & $[65.12,\,119.67]$ & $[65.51,\,114.90]$ \\
    $\sin\theta$ & $[0.001,\,0.15]$ & $[0.00101,\,0.14932]$ & $[0.01066,\,0.14932]$ \\
    $\lambda_{HS}$ & $[-0.15,\,0.15]$ & $[-0.1499,\,0.1481]$ & $[-0.1472,\,0.1481]$ \\
    $\mu_S$ [GeV] & $[-20,\,20]$ & $[-19.79,\,19.85]$ & $[-19.52,\,19.85]$ \\
    $\lambda_S$ & $[0.1,\,1]$ & $[0.100,\,0.996]$ & $[0.101,\,0.942]$ \\
    \bottomrule
  \end{tabular*}
\end{table}

Among the parameter points considered in our scan, BP2
provides the best fit to the LZ data, with a DM mass of
$68.04\,\mathrm{GeV}$ and a mass splitting of
$780.12\,\mathrm{keV}$. BP1 and BP4 also give good fits,
while BP3 predicts the largest signal in the scintillation
interval containing LZ230616. Although BP3 yields more
events near the candidate energy, the data at lower recoil
energies favor the smaller signal predicted by BP2.

Our results show that exothermic scattering in the
two-Majorana-fermion Higgs-portal model offers a viable
interpretation of the LZ excess. In particular, both BP2
and BP3 improve the fit relative to the background-only
hypothesis in our approximate likelihood analysis.
The suppression of the xenon nuclear response at high
momentum transfer implies that most of the accompanying
recoils are expected at lower energies. Future xenon
experiments with larger exposures will therefore be able
to test this interpretation through the shape of the
recoil spectrum.

\appendix

\bibliography{ref_2MLE_V13 }
\end{document}